\documentclass[conference,a4paper]{IEEEtran}

\usepackage[T1]{fontenc}
\usepackage{amsmath,amssymb,bm}
\usepackage{graphicx,booktabs,cite,xcolor,array}
\usepackage{balance}

\title{Task-Specific Dynamic Control of Rydberg RF Receivers
for Pulse-Delay Estimation}

\author{
\IEEEauthorblockN{Fr\'ed\'eric Munoz}
\IEEEauthorblockA{CEA-Leti, Universit\'e Grenoble Alpes, Grenoble, France\\
frederic.munoz@cea.fr}
}

\newcommand{\CPeakCap}{20}
\newcommand{\CStaticSigma}{2.031}
\newcommand{\CGateSigma}{1.150}
\newcommand{\CGateGain}{4.943}
\newcommand{\CSinSigma}{1.346}
\newcommand{\CSinGain}{3.577}
\newcommand{\CStaticRms}{20}
\newcommand{\CGateRms}{16.436}
\newcommand{\CSinRms}{14.525}
\InputIfFileExists{paper_values.tex}{}{}

\begin{document}
\maketitle

\begin{abstract}
This paper investigates task-specific dynamic optical control for local radio-frequency (RF) pulse-delay estimation in a Rydberg receiver. A four-level, Doppler-averaged model with photon-shot-noise-limited optical readout is considered. A weak Gaussian RF pulse is received at zero intermediate frequency using an RF local oscillator. The signal amplitude and phase are treated as nuisance parameters. Static control, sinusoidal optical-power modulation, and switch-and-hold control are independently optimized under a common 20~MHz coupling ceiling. Both dynamic families include a first-order optical-power actuator. A diagnostic sweep favors switch-and-hold control at the tested actuator rise times from 10 to 160~ns. For a 20~ns 10--90\% power rise time, switch-and-hold control reduces the local delay Cram{\'e}r--Rao bound from 2.031 to 1.150~ns, corresponding to an information gain of 4.943~dB relative to the independently optimized static receiver. These  dynamic controls provide additional delay information beyond static operating-point optimization under the same peak coupling constraint.
\end{abstract}

\begin{IEEEkeywords}
Rydberg atoms, RF sensing, Fisher information, delay estimation,
dynamic control, transient sensing.
\end{IEEEkeywords}

\section{Introduction}

Rydberg-atom radio-frequency (RF) receivers use the strong electric-dipole coupling of highly excited states to convert an RF field into an optical response. Electromagnetically induced transparency (EIT) and Autler--Townes spectroscopy enable directly traceable electric-field measurements \cite{Holloway2014}. In addition, an RF local oscillator (LO) enables weak-field reception with phase and frequency resolution in atomic superheterodyne architectures \cite{Jing2020}.

The choice of receiver settings depends on the parameter to be estimated. Fisher-information analyses have related photon shot noise and atomic response to electrometry sensitivity \cite{Liu2026}, while static receiver parameters have been optimized for channel capacity \cite{Qu2026}. Rydberg sensing has also been investigated for ranging and joint delay--Doppler estimation through waveform design and signal processing \cite{ChenRanging2025,Kim2026}.

Optimizing delay estimation is relevant to range tracking after target acquisition, when the echo delay is estimated relative to an expected arrival time~\cite{Bystrov2013}. Gaussian pulse envelopes have also been used in radar tracking studies~\cite{Wang2019}. This setting motivates the locally synchronized reception considered here, with a fixed Gaussian RF pulse used as a simplified echo model to investigate how receiver dynamics affect local delay information. An illustrative X-band operating frequency near 9.2~GHz corresponds to the $61D_{5/2}\leftrightarrow62P_{3/2}$ RF transition in $^{87}$Rb, accessed through the optical ladder $5S_{1/2}\rightarrow5P_{3/2}\rightarrow61D_{5/2}$~\cite{Hao2024}.

For short pulses, the receiver dynamics govern how timing information is transferred to the optical record. Time-dependent Rydberg EIT and the transient response to pulsed RF fields have been measured and modeled \cite{Sapiro2020,Bohaichuk2022}. Optical modulation has also been used to improve receiver sensitivity and extend bandwidth, with recent work optimizing the modulation parameters for this frequency-domain objective \cite{Trinh2024,Branco2026}.

In this paper, the receiver's optical coupling trajectory is optimized specifically for RF-pulse delay estimation. The objective is nuisance-eliminated delay information for a fixed Gaussian RF pulse. Sinusoidal optical-power modulation and switch-and-hold control are compared with an independently optimized static receiver under the same peak coupling constraint, with a first-order optical-power actuator included in both dynamic families.

\section{Receiver and Delay-Estimation Model}

\subsection{Atomic dynamics}

\begin{figure}[t]
\centering
\includegraphics[width=\columnwidth]{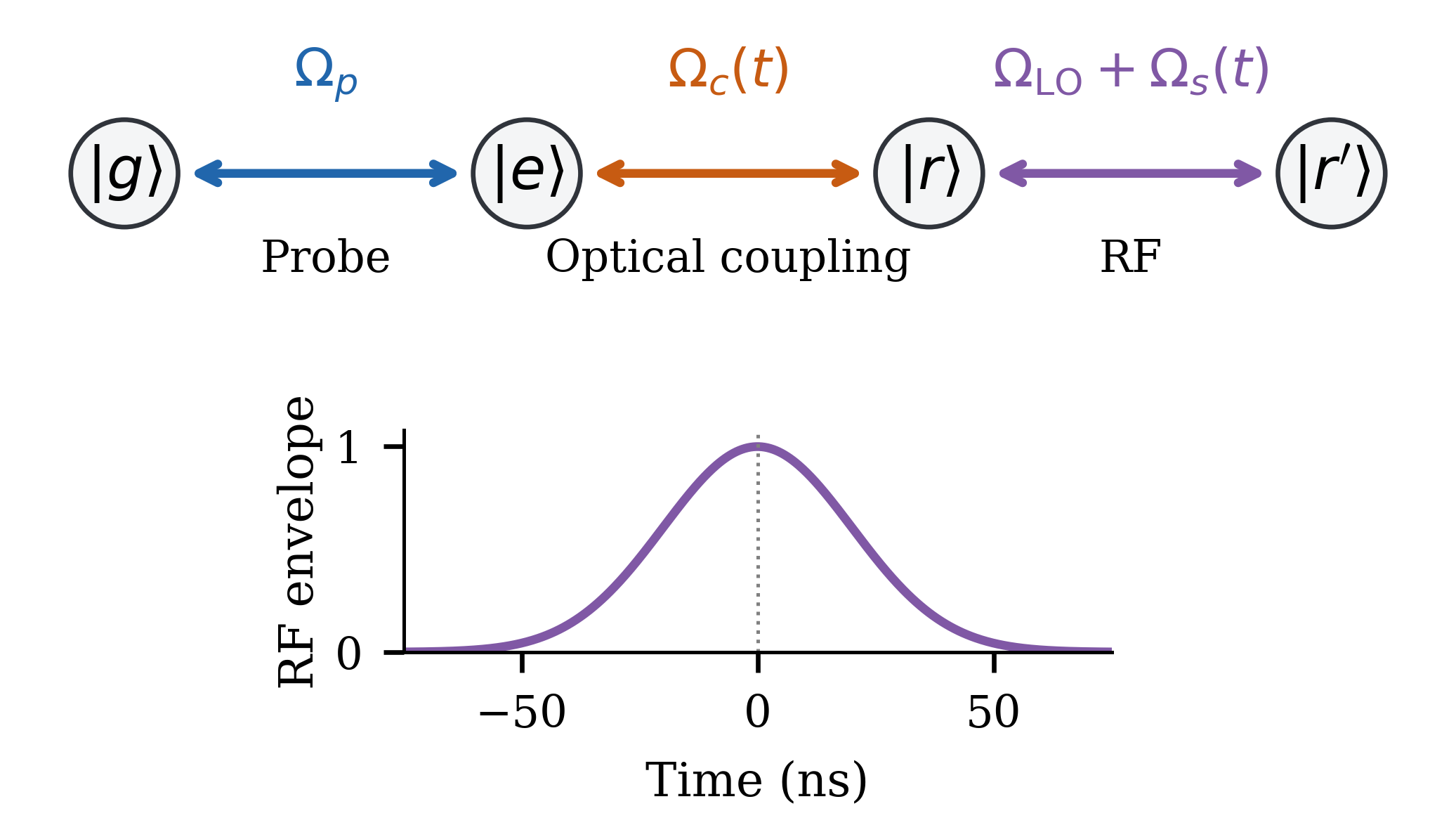}
\caption{Four-level transition connectivity and Gaussian-pulse delay task. The RF LO and signal drive the same $|r\rangle\leftrightarrow|r'\rangle$ transition at zero intermediate frequency.}
\label{fig:receiver}
\end{figure}

The four-level system shown in Fig.~\ref{fig:receiver} comprises a probe-driven transition $|g\rangle\leftrightarrow|e\rangle$, a controlled coupling transition $|e\rangle\leftrightarrow|r\rangle$, and an LO-assisted RF transition $|r\rangle\leftrightarrow|r'\rangle$. For each longitudinal velocity class $v$, the density matrix follows a Lindblad master equation \cite{Lindblad1976},
\begin{equation}
\dot{\rho}_v
=-\frac{i}{\hbar}[H_v,\rho_v]
+\sum_k\mathcal{D}[L_k]\rho_v,
\label{eq:lindblad}
\end{equation}
where $\mathcal{D}[L]\rho=L\rho L^\dagger-\{L^\dagger L,\rho\}/2$. The off-diagonal Hamiltonian couplings follow the $-\hbar\Omega/2$ convention. For counterpropagating optical fields, the velocity-dependent angular detunings are
\begin{align}
\Delta_p(v)&=-2\pi v/\lambda_p,\\
\Delta_2(v,t)&=\Delta_c(t)+2\pi v(1/\lambda_c-1/\lambda_p).
\end{align}
For the ordered states $(|e\rangle,|r\rangle,|r'\rangle)$, the diagonal entries of $H_v/\hbar$ are $-\Delta_p$, $-\Delta_2$, and $-(\Delta_2+\Delta_{\mathrm{LO}})$, respectively.

The collapse operators describe effective population decay along the $e\rightarrow g$, $r\rightarrow e$, and $r'\rightarrow r$ transitions. The corresponding rates and the remaining physical parameters are reported in Table~\ref{tab:model}. No separate transit-time or pure-dephasing channel is included. The absorptive observable, $y(t)=\operatorname{Im}\langle\rho_{eg}(t)\rangle_v$, is obtained by one-dimensional Maxwell--Boltzmann averaging.

\begin{table}[t]
\centering
\caption{Physical parameters of the numerical receiver model. The population-decay rates are prescribed effective parameters.}
\label{tab:model}
\small
\begin{tabular}{@{}ll@{}}
\toprule
Quantity & Value\\
\midrule
Species, temperature, cell length & $^{87}$Rb, 320~K, 5~cm\\
Probe/coupling wavelengths & 780.24 / 480~nm\\
Probe Rabi frequency $\Omega_p/2\pi$ & 0.8~MHz\\
Probe power, detection efficiency & 6~$\mu$W, 1\\
Nominal signal amplitude $A_0/2\pi$ & 100~kHz\\
$(\Gamma_e,\Gamma_r,\Gamma_{r'})/2\pi$ & $(6.4,0.50,0.60)$~MHz\\
Natural $^{87}$Rb abundance factor & 0.2783\\
Coupling ceiling $\Omega_{\mathrm{cap}}/2\pi$ & 20~MHz\\
\bottomrule
\end{tabular}
\end{table}

\subsection{Signal, linear response, and Fisher information}

In the LO rotating frame, the weak RF pulse is
\begin{equation}
\Omega_s(t,A,\tau,\phi)
=A\exp\!\left[-\frac{(t-t_c-\tau)^2}{2\sigma^2}\right]e^{i\phi},
\label{eq:signal}
\end{equation}
where $A$ is the signal Rabi angular frequency, $\phi$ is its phase relative to the LO, and $\tau$ is the residual delay relative to the nominal arrival time $t_c$. The parameter vector is
\begin{equation}
\bm\theta=(A,q_\tau,\phi),\qquad
q_\tau=\tau/t_\tau,\qquad t_\tau=10~\mathrm{ns}.
\label{eq:parameters}
\end{equation}
The pulse has $\sigma=20$~ns, corresponding to an amplitude full width at half maximum (FWHM) of 47.10~ns. The nominal arrival time is $t_c=0$, and the observation interval is $\mathcal T=[-500,900]$~ns.

Locally synchronized reception is considered. The signal response is linearized about the signal-free, LO-driven trajectory. The background atomic dynamics remain fully time-dependent, and first-order sensitivity states provide the response derivatives at $A=A_0$, $\tau=0$, and $\phi=0$. The controls remain fixed relative to $t_c$ and do not follow the unknown residual delay.

The optical transmission is given by $T(t)=\exp[-\alpha y(t)]$, with
\begin{equation}
\alpha=\frac{2k_p\ell N_{87}|d_{eg}|^2}
{\epsilon_0\hbar\Omega_p},\qquad
\Phi_{\mathrm{in}}=\frac{\eta_dP_p}{hc/\lambda_p}.
\end{equation}
Here, $k_p=2\pi/\lambda_p$, $\ell$ is the cell length, $N_{87}$ is the $^{87}$Rb number density, $d_{eg}$ is the probe-transition dipole matrix element, and $P_p$ and $\eta_d$ are the incident probe power and detection efficiency.
For independent Poisson photon counts with mean detected flux $\Phi_{\mathrm{in}}T(t)$, the classical Fisher information (FI) matrix is \cite{SnyderMiller1991}
\begin{equation}
F_{ij}=\Phi_{\mathrm{in}}\alpha^2
\int_{\mathcal T}T(t)
\frac{\partial y(t)}{\partial\theta_i}
\frac{\partial y(t)}{\partial\theta_j}\,dt.
\label{eq:psn_fim}
\end{equation}
For fixed optical parameters, the common prefactor $\Phi_{\mathrm{in}}\alpha^2$ does not affect the optimum and is restored when absolute Cram\'er--Rao bounds (CRLBs) are calculated. The weighting uses the background transmission, consistently with the leading-order weak-signal approximation.

Technical laser and detector noise, finite detection bandwidth, calibration uncertainty, beam inhomogeneity, additional actuator nonlinearities, and modulation overhead are excluded.

With amplitude and phase treated as nuisance parameters, $\bm\eta=(A,\phi)$, the effective delay information is obtained from the Schur complement \cite{Kay1993},
\begin{equation}
F_{q_\tau,\mathrm{eff}}
=F_{q_\tau q_\tau}
-F_{q_\tau\eta}F_{\eta\eta}^{+}F_{\eta q_\tau},
\label{eq:schur}
\end{equation}
where $+$ denotes the Moore--Penrose pseudoinverse \cite{LiYeh2012}. At the phase-aligned operating point, the first-order sensitivity to RF phase vanishes, so nuisance elimination reduces to projecting out amplitude, giving $F_{q_\tau,\mathrm{eff}}=F_{q_\tau q_\tau}-F_{q_\tau A}^{2}/F_{AA}$. The local phase CRLB is undefined. The corresponding lower bound on the standard deviation of the delay estimate is then given by
\begin{equation}
\sigma_\tau^{\mathrm{CRLB}}
=\frac{t_\tau}{\sqrt{F_{q_\tau,\mathrm{eff}}}}.
\label{eq:delay_bound}
\end{equation}
For brevity, $\sigma_\tau$ denotes this bound below.
The information gain of a dynamic design relative to its matched static baseline is defined as
\begin{equation}
G_\tau=10\log_{10}\!\frac{F_{q_\tau,\mathrm{eff}}^{\mathrm{dyn}}}
{F_{q_\tau,\mathrm{eff}}^{\mathrm{stat}}}
=20\log_{10}\!\frac{\sigma_\tau^{\mathrm{stat}}}
{\sigma_\tau^{\mathrm{dyn}}}.
\label{eq:gain}
\end{equation}

\begin{table}[t]
\centering
\caption{Matched timing performance for a 20~ns power rise time. RMS denotes the root-mean-square realized coupling $\Omega_c/(2\pi)$ over the observation window, in MHz.}
\label{tab:final}
\small
\begin{tabular}{@{}lccc@{}}
\toprule
Design & $\sigma_\tau$ (ns) & $G_\tau$ (dB) & RMS (MHz)\\
\midrule
Static & \CStaticSigma & 0 & \CStaticRms\\
Sinusoidal power & \CSinSigma & \CSinGain & \CSinRms\\
Switch-and-hold & \CGateSigma & \CGateGain & \CGateRms\\
\bottomrule
\end{tabular}
\end{table}

\section{Dynamic Control and Numerical Design}

\subsection{Control families and resource constraint}

The static receiver is defined by the constant controls $(\Omega_c,\Delta_c,\Omega_{\mathrm{LO}},\Delta_{\mathrm{LO}})$. For both dynamic families, the optical actuator filters power. The delivered power $p=P/P_{\mathrm{cap}}$ and commanded power $p_{\mathrm{cmd}}$ are normalized by the same ceiling $P_{\mathrm{cap}}$. The actuator model is
\begin{equation}
\tau_a\dot p(t)+p(t)=p_{\mathrm{cmd}}(t),\qquad
\Omega_c(t)=\Omega_{\mathrm{cap}}\sqrt{p(t)}.
\label{eq:actuator}
\end{equation}
The optical-power 10--90\% rise time is $t_{10-90}=\ln(9)\tau_a$. Reference rise time $t_{10-90}=20$~ns corresponds to $\tau_a=9.1024$~ns and a power-response bandwidth $f_{3\mathrm{dB}}=(2\pi\tau_a)^{-1}=17.485$~MHz.

Let $p_l$ and $p_h$ denote the low and high normalized commanded powers, with $0\leq p_l\leq p_h\leq1$. The switch-and-hold command steps from $p_l$ to $p_h$ at $t_s$. The normalized step response and realized power are
\begin{align}
r_a(t)&=\begin{cases}0,&t\leq t_s,\\
1-e^{-(t-t_s)/\tau_a},&t>t_s,\end{cases}\\
p(t)&=p_l+(p_h-p_l)r_a(t).
\label{eq:gate}
\end{align}

For sinusoidal optical-power modulation, $\bar p=(p_l+p_h)/2$, $\delta p=(p_h-p_l)/2$, and $\omega_m=2\pi f_{\mathrm{mod}}$. The command is $p_{\mathrm{cmd}}(t)=\bar p+\delta p\sin(\omega_m t+\varphi_m)$. In periodic steady state,

\begin{equation}
p(t)=\bar p+\frac{\delta p\sin[\omega_m t+\varphi_m-\arctan(\omega_m\tau_a)]}
{\sqrt{1+(\omega_m\tau_a)^2}}.
\label{eq:sincontrol}
\end{equation}

Thus the sinusoid is applied to commanded power, and the realized Rabi frequency follows the square-root map in~\eqref{eq:actuator}. The commanded power limits correspond to the equivalent Rabi frequencies $\Omega_{l,h}^{\mathrm{cmd}}=\Omega_{\mathrm{cap}}\sqrt{p_{l,h}}$. The extrema of the delivered waveform depend on the actuator response.

All three families share the pointwise constraint
\begin{equation}
0\leq\Omega_c(t)/2\pi\leq\CPeakCap{}~\mathrm{MHz}.
\label{eq:peakconstraint}
\end{equation}

Detunings were included in the searches. All three retained designs in Table~\ref{tab:final} have zero applied optical and RF detuning.

The realized RMS coupling and average $\Omega_c^2$ are evaluated over this window. Static and switch-and-hold receivers are initialized in the stationary state associated with their pre-observation controls. For sinusoidal control, the dynamics are evolved for 4~$\mu$s before observation. Preparation is outside the common observation interval.

\begin{figure}[t]
\centering
\includegraphics[width=\columnwidth]{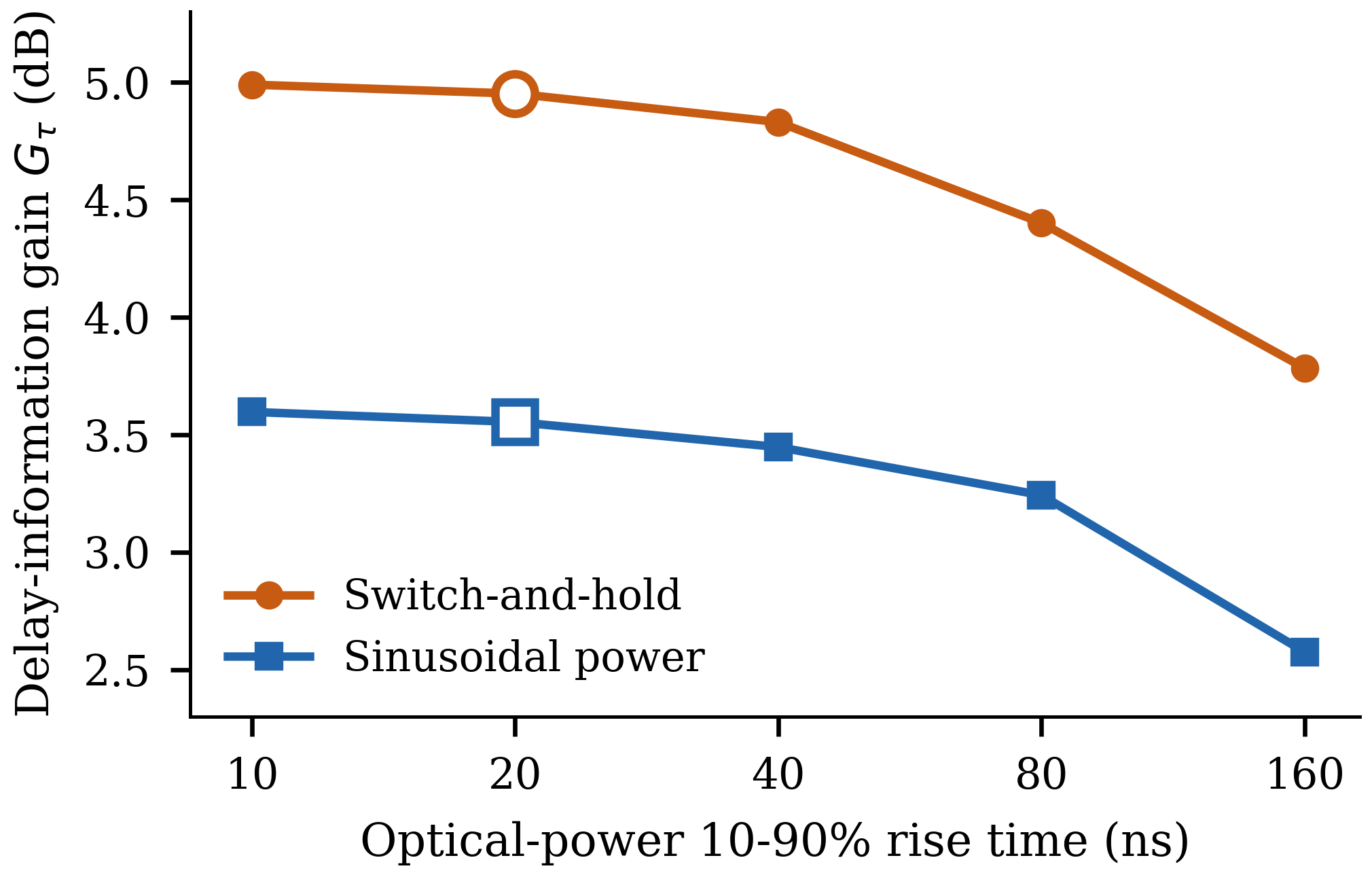}
\caption{{Diagnostic actuator sweep under the common coupling ceiling. Gains are relative to a static reference evaluated on the same grid. Open markers highlight the 20~ns rise time.}}
\label{fig:actuator_sweep}
\end{figure}

\subsection{Optimization and numerical settings}

Bounded multistart local searches independently optimize the three control families. The static search varies the four constant controls. The switch-and-hold search varies the two commanded coupling levels, preparation and sensing detunings, LO amplitude and detuning, and $t_s$. The sinusoidal search varies the two commanded levels, coupling detuning, LO amplitude and detuning, modulation frequency, and command phase. The actuator rise time is fixed within each search.

For a 20~ns rise time, the static and switch-and-hold designs are retained from the fine searches. The three retained parameter vectors are then evaluated without further optimization at $\Delta v=0.5$~m/s. Both this comparison and the diagnostic sweep use $\Delta t=0.5$~ns and $|v|\leq400$~m/s.

\begin{figure*}[t]
\centering
\includegraphics[width=0.98\textwidth]{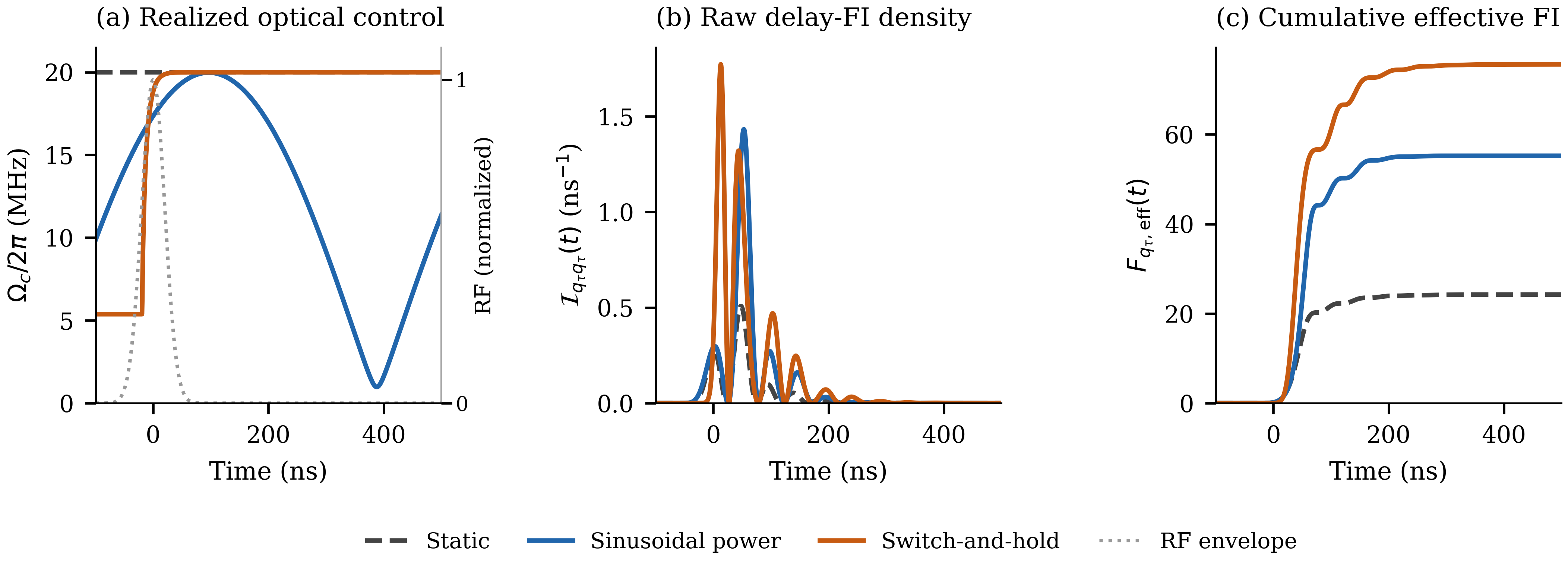}
\caption{Time-resolved response for the 20~ns designs in Table~\ref{tab:final}. (a) RF envelope and realized coupling for all three designs. (b) Raw delay-FI density. (c) Cumulative effective delay FI, with amplitude eliminated from each record prefix. The full observation window is integrated. The displayed interval focuses on the pulse and response.}
\label{fig:information}
\end{figure*}

\section{Results and Discussion}

\subsection{Actuator-limited delay-control performance}

Fig.~\ref{fig:actuator_sweep} shows that the retained switch-and-hold candidates give higher delay information than the sinusoidal candidates at all five tested rise times. The gain decreases as the actuator becomes slower.

For the 20~ns actuator, Table~\ref{tab:final} reports a delay CRLB reduction from \CStaticSigma{} to \CGateSigma{}~ns with switch-and-hold control, giving \CGateGain{}~dB. The retained sinusoidal design gives \CSinSigma{}~ns and \CSinGain{}~dB. The retained switch-and-hold control parameters are reported in Table~\ref{tab:gate_parameters}. The switch-and-hold receiver uses 0.675 times the average coupling power of the static receiver over the observation window.

\begin{table}[t]
\centering
\begingroup
\caption{{Retained parameters for the 20~ns optical-power actuator. Coupling levels are equivalent Rabi frequencies corresponding to the commanded power limits. $t_s$ is relative to the nominal arrival $t_c=0$.}}
\label{tab:gate_parameters}
\footnotesize
\setlength{\tabcolsep}{2pt}
\begin{tabular}{@{}lcc@{}}
\toprule
Parameter & Switch-and-hold & Sinusoidal\\
\midrule
$(\Omega_l^{\mathrm{cmd}},\Omega_h^{\mathrm{cmd}})/2\pi$ (MHz) & $(5.379,20.000)$ & $(2.717\!\times\!10^{-4},20.000)$\\
$(p_l,p_h)$ & $(0.07233,0.99997)$ & $(1.845\!\times\!10^{-10},0.99997)$\\
$\Omega_{\mathrm{LO}}/2\pi$ (MHz) & $5.000$ & $5.124$\\
$\Delta_c/2\pi$ (MHz) & $0$ & $0$\\
$\Delta_{\mathrm{LO}}/2\pi$ (MHz) & $0$ & $0$\\
Step time $t_s$ (ns) & $-19.250$ & ---\\
$f_{\mathrm{mod}}$ (MHz) & --- & $1.714$\\
Command phase $\varphi_m$ (rad) & --- & $0.6325$\\
\bottomrule
\end{tabular}
\endgroup
\end{table}

\subsection{Time-resolved response and information}

 Fig.~\ref{fig:information} compares the static, sinusoidal, and switch-and-hold responses for the 20~ns designs. Panel~(a) shows the realized coupling after optical-power filtering for the dynamic designs, together with the static coupling. Panels~(b) and~(c) show how the delay information develops during the response.

Writing $K=\Phi_{\mathrm{in}}\alpha^2$, the raw delay-FI density is
\begin{equation}
\mathcal I_{q_\tau q_\tau}(t)=K T(t)[\partial_{q_\tau}y(t)]^2.
\label{eq:density}
\end{equation}
For each record prefix $[t_0,t]$, with $t_0=-500$~ns, integrating~\eqref{eq:psn_fim} up to $t$ gives a cumulative matrix $F(t)$. The effective delay information is then calculated using~\eqref{eq:schur}. Thus panel~(b) shows the raw delay-FI density, while panel~(c) applies nuisance elimination to the cumulative matrix. At the end of the observation window, the cumulative effective information yields the gain reported in Table~\ref{tab:final}.

\section{Conclusion}

Task-specific dynamic optical control improves local RF-pulse delay information in the modeled Rydberg receiver under a common 20~MHz coupling ceiling. With a first-order optical-power actuator and a 20~ns rise time, switch-and-hold control reduces the delay CRLB from \CStaticSigma{} to \CGateSigma{}~ns, giving \CGateGain{}~dB relative to the independently optimized static receiver, while using 0.675 times its average coupling power over the observation window. Switch-and-hold control also provides more delay information than the retained sinusoidal designs at all tested rise times. These results support task-specific design of atomic receiver dynamics for transient RF sensing.


\end{document}